\documentclass[authoryear,review,12pt]{elsarticle}
\usepackage{placeins}

\usepackage{bm}
\usepackage{amssymb}
\usepackage{amsthm}
\usepackage{amsmath}
\usepackage[linesnumbered,ruled,lined]{algorithm2e}
\graphicspath{{./}}
\usepackage{booktabs}
\usepackage{multirow}
\usepackage{array}
\usepackage{hyperref}
\usepackage{xcolor}
\usepackage{lineno}
\usepackage{float}
\usepackage[outline]{contour}
\usepackage{caption}

\definecolor{citationblue}{RGB}{91,155,213}
\definecolor{commandblue}{RGB}{31,78,121}
\hypersetup{colorlinks=true,linkcolor=black,citecolor=citationblue,urlcolor=citationblue}

\makeatletter
\patchcmd{\pprintMaketitle}
  {\ifvoid\keybox\else\unvbox\keybox\par\vskip10pt\fi\hrule\vskip12pt}
  {\ifvoid\keybox\else\unvbox\keybox\par\vskip10pt\fi}
  {}{}
\makeatother

\begin{document}

\begin{frontmatter}

\title{A large language model framework with structural and physical constraints for granular flow modelling}

\author[aff1,aff2,aff3]{Shuang Li}
\author[aff1,aff2]{Ming Peng\corref{cor1}}
\author[aff1,aff2]{Zhenming Shi}
\author[aff4,aff3]{Dong Wu}
\author[aff3]{Xiangyu Hu\corref{cor1}}

\address[aff1]{State Key Laboratory of Disaster Reduction in Civil Engineering, Tongji University, Shanghai 200092, China}
\address[aff2]{Department of Geological and Hydraulic Engineering, College of Civil Engineering, Tongji University, Shanghai 200092, China}
\address[aff3]{Department of Mechanical Engineering, Technical University of Munich, 85748 Garching, Germany}
\address[aff4]{EinSIMO GmbH, 80687 Munich, Germany}
\cortext[cor1]{Corresponding author}

\begin{abstract}
Large language models (LLMs) provide a natural language interface for translating physical descriptions into executable numerical models, a task that still requires substantial engineering knowledge. Geometry, materials, boundary conditions, and numerical controls must conform to physical relations and to the representation required by the solver. However, hallucinations and nondeterminism in unconstrained LLM outputs may produce incomplete structures and physically inconsistent settings. 
To solve it, this study presents an open-source computational framework that couples probabilistic LLM reasoning with deterministic numerical simulation. Example configurations encode prior modelling practice, schemas formalise structural constraints, and physics-informed guidance supplies physical rules. These representations constrain LLM reasoning, while deterministic validation and correction prevent remaining violations from reaching numerical execution. The framework is implemented for granular flow simulation using smoothed particle hydrodynamics (SPH). Visual inspection and updates in natural language retain researcher oversight.
The framework is evaluated through a granular column collapse and a field-scale landslide over complex terrain. Repeated tests produced stable, executable configurations, and comparisons in which individual knowledge components were removed identified the hallucination errors controlled by each representation. All generation attempts were completed in less than three minutes. The results demonstrate how prior modelling practice together with structural and physical constraints can connect natural language descriptions with deterministic simulation while supporting reliable and efficient construction of executable models.
\end{abstract}


\end{frontmatter}

\clearpage

\section{Introduction}\label{sec:introduction}

\begin{figure}[htbp]
    \centering
    \includegraphics[width=0.96\textwidth,height=0.68\textheight,keepaspectratio]{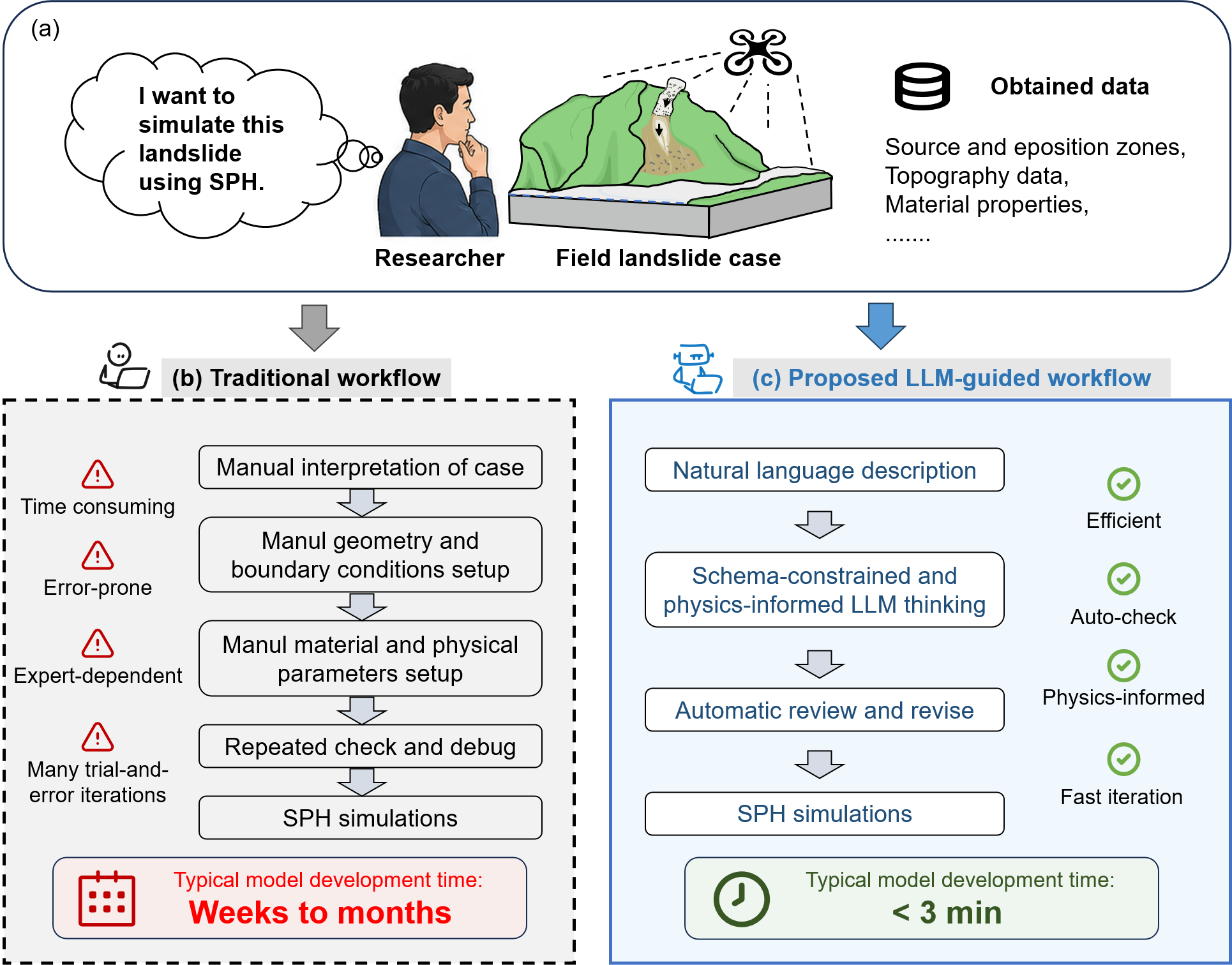}
    \caption{Knowledge-intensive construction of an executable granular flow model and the proposed LLM workflow with structural and physical constraints.}
    \label{fig:overview}
\end{figure}

Constructing an executable numerical model from field observations, laboratory measurements, and a researcher's physical intent is a knowledge-intensive engineering task. The modeller must select compatible representations of geometry, material behaviour, boundary conditions, and numerical controls, then express them in the structure required by a particular solver. Consider, for example, an engineering geology researcher seeking to simulate a recent landslide, as shown in Fig.~\ref{fig:overview}(a). Field surveys, terrain data, and material characterisation may provide the essential physical inputs, but converting them into a reliable numerical model still requires specialist modelling and software knowledge. In the traditional workflow shown in Fig.~\ref{fig:overview}(b), this knowledge is applied manually through configuration, checking, debugging, and repeated trial and error, making model construction slow and prone to errors.

This challenge is pronounced for geohazards such as landslides, debris flows, and avalanches, which are often governed by the large deformation behaviour of granular flows. Conventional methods based on meshes, such as the finite element method (FEM), may suffer from severe mesh distortion and loss of numerical accuracy under extremely large deformation \citep{bui2008lagrangian}. Smoothed particle hydrodynamics (SPH) is a fully Lagrangian particle method that represents the simulated continuum using freely moving particles carrying physical quantities such as mass, density, velocity, and stress \citep{liu2010smoothed,monaghan2012smoothed,zhang2022review}. This representation is well suited to tracking large deformation, free surfaces, and material interfaces, making SPH a widely adopted method for simulating granular materials in geohazard processes \citep{bui2021smoothed,zhang2024riemann,li2024Dambreach}.

To support the application of SPH to granular flow problems, the available modelling tools can be broadly grouped into open-source libraries and dedicated software packages. The former typically provide the complete underlying computational code along with representative example cases, such as SPHinXsys \citep{zhang2021sphinxsys}, GeoDualSPHysics \citep{feng2025geodualsphysics}, and LOQUAT \citep{peng2019loquat}. They substantially reduce the need to implement a particle solver from scratch. Nevertheless, such libraries often contain extensive and highly coupled codebases, and adapting an existing example to a new geohazard scenario still requires researchers to understand the library architecture, modify source files, configure model parameters, and resolve potential compilation and runtime issues. Their learning and development costs therefore remain considerable, particularly for researchers without extensive programming experience.

Dedicated granular flow simulation software, such as GeoXPM \citep{bui2023geoxpmManual}, LPF3D \citep{gao2024LPF3D}, and CoSim \citep{xu2022sphCosim}, has also been developed to lower the modelling barrier by providing graphical interfaces for geometry definition, parameter specification, and simulation setup. GeoXPM \citep{bui2023geoxpmManual}, for example, provides a convenient and powerful interface based on FreeCAD for model setup. These interfaces can substantially simplify routine model configuration. However, researchers still need to invest considerable effort in learning the workflow of each software package. Incorrect or incomplete inputs are generally difficult to diagnose and correct automatically, while limited access to source code may further restrict customisation and extension by advanced researchers. Existing libraries and software packages reduce some coding and setup effort, but researchers still need to interpret the physical problem, select appropriate modelling components, and translate field data into inputs required by the solver. Consequently, bridging human modelling intent and an executable SPH model remains laborious, dependent on specialist expertise, and prone to errors.

AI and machine learning are increasingly being combined with conventional numerical methods across computational science. Integration frameworks have coupled machine-learning components directly with established CFD programs while addressing data exchange and heterogeneous execution \citep{Sun2024Generalized}. Neural solvers have also been developed to learn multiscale fluid dynamics while retaining both local interactions and long-range dependencies \citep{Jiang2026LocalGlobal}.

In another direction, controlled on-the-fly surrogate models can accelerate a simulation, but their use requires explicit safeguards against unphysical transitions and inaccurate dynamics \citep{Tynes2026Blend}. Questions of reliability therefore remain central: comparisons of physics-informed neural networks with conventional numerical solutions show that physical constraints alone do not guarantee trustworthy simulation results \citep{Sluzalec2026Reliable}. These developments demonstrate the potential of AI-assisted scientific computing, but they mainly address learned solution representations, surrogate acceleration, or coupling between AI components and existing solvers rather than constructing an executable numerical model from high-level researcher intent.

Large language models (LLMs), such as GPT \citep{achiam2023gpt}, offer a complementary capability: following natural language instructions, extracting relevant information, and translating conceptual descriptions into structured outputs or source code \citep{dong2025automating,deotale2026all}. LLM-agent research has further explored hierarchical task decomposition and iterative self-critique for long-horizon goals \citep{Bidochko2026Thought}. For scientific simulation, however, reliable model construction additionally requires explicit representations of solver structure and physical admissibility. Instead of manually interpreting the case and editing each setting required by the solver, researchers can describe the intended granular flow scenario directly in natural language. As illustrated in Fig.~\ref{fig:overview}(c), the LLM generates a configuration under schema constraints and physical guidance, automatic review and revision check it, and the validated configuration is used to build an executable SPH model. This replaces much of the manual setup and repeated debugging with an efficient, automatically checked, and rapidly iterative workflow that operates within minutes. The LLM does not replace either the researcher or the deterministic SPH solver; it accelerates the translation from physical intent to an editable, inspectable, and executable SPH model.

However, directly using an unconstrained LLM to generate simulation inputs remains unreliable \citep{dong2025automating}. Hallucination is an important limitation of LLMs \citep{farquhar2024hallucinations}. It refers to the tendency of LLMs to generate outputs that may omit required information, invent unsupported API elements, or contain internal inconsistencies despite appearing fluent and plausible \citep{huang2025hallucination,zhang2025practicalhallucination}. In an SPH context, these failures may appear as missing constitutive parameters, incorrect data types or units, incompatible vector dimensions, or invalid combinations of geometry, materials, boundary conditions, and solver settings. Repeated prompting also does not necessarily produce identical outputs \citep{ouyang2025nondeterminism}. Understanding natural language alone is therefore insufficient to guarantee that an SPH case generated by an LLM is complete, reproducible, and executable.

The unresolved question is therefore how to build a controlled interface between probabilistic language reasoning and deterministic scientific computing. The workflow in Fig.~\ref{fig:overview}(c) addresses this question through three forms of represented knowledge. Supported examples encode executable prior modelling practice, schema constraints formalise structural and relational requirements, and physical guidance specifies admissible ranges and coupled parameter relations \citep{geng2025structured,dong2025automating,zhang2026agentic}. Before numerical execution, automatic validation checks the generated configuration against this knowledge and either applies a deterministic correction or returns a localised error for revision. Visual preview provides a further check by the researcher. In this arrangement, executable, structural, and physical knowledge guard against different hallucination errors without giving up interaction in natural language.

The study examines whether this controlled interface can yield stable and repeatable executable configurations despite LLM hallucination and nondeterminism. It also separates the contributions of executable, structural, and physical knowledge to configuration conformity, physical consistency, and executability. Granular-flow SPH provides the application through which the computational framework is evaluated, using repeated generation for 2D and 3D cases and controlled removal of each knowledge safeguard. Section~\ref{sec:methodology} describes the framework, Section~\ref{sec:applications} presents the two applications, and Section~\ref{sec:discussion} reports generation stability and the component removal results. Section~\ref{sec:conclusion} gives the main conclusions. The proposed framework is openly available at \url{https://xiangyu-hu.github.io/SPHinXsim/}; SPHinXsys, which performs the SPH computations, is available at \url{https://www.sphinxsys.org/}.
\section{Methodology}\label{sec:methodology}

\subsection{Overview of the LLM configuration workflow}\label{sec:workflow_overview}

\begin{figure}[H]
    \centering
    \includegraphics[width=0.9\textwidth,height=0.8\textheight,keepaspectratio]{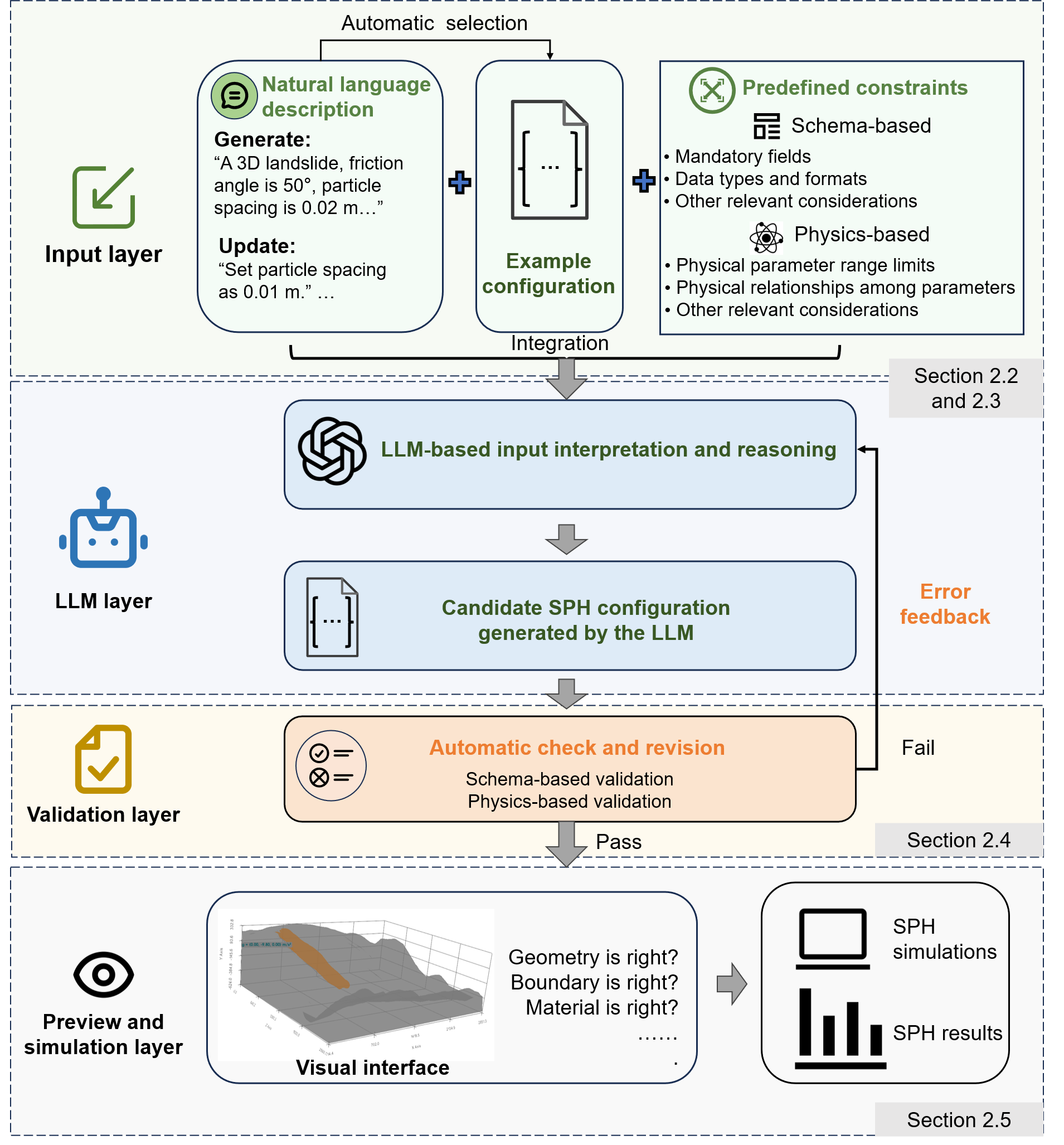}
    \caption{LLM configuration workflow with structural and physical constraints and comprising four layers: input, LLM, validation, and preview and simulation.}
    \label{fig:workflow}
\end{figure}

Fig.~\ref{fig:workflow} divides the framework into four functional layers: input, LLM, validation, and preview and simulation. They translate a description of a granular flow problem in natural language into a validated configuration, from which an executable SPH model is built and run. This architecture assigns distinct roles to probabilistic language reasoning and deterministic engineering computation. The LLM interprets the researcher's intent, whereas model structures, physical relations, compliance rules, and numerical execution are defined and controlled outside the model. Represented knowledge constrains generation; validation, correction, and visual inspection catch remaining violations before simulation.

The input layer combines the researcher's natural language description with three forms of engineering knowledge represented for machine use: an automatically selected example configuration, predefined schema constraints, and physical rules. The LLM layer interprets the request within this represented knowledge and generates a candidate SPH configuration. Sections~\ref{sec:structured_configuration} and~\ref{sec:initial_generation} describe the standardised configuration interface and the integration of these inputs for LLM generation, respectively.

The validation layer checks the candidate configuration for structural and physical consistency. It applies deterministic repairs when a unique correction is available and otherwise returns localised error feedback to the LLM for revision. This validation and repair process is described in Section~\ref{sec:validation_repair}.

The preview and simulation layer renders the validated configuration so that the researcher can inspect its geometry, boundaries, materials, gravity, and particle spacing. Settings can be updated in natural language and passed through the same validation sequence before the executable SPH model is built and run by the deterministic solver. This inspection and update process is described in Section~\ref{sec:preview_execution}.
\subsection{Structured SPH configuration as executable knowledge}
\label{sec:structured_configuration}

The framework uses JSON as a standardised, machine-readable SPH configuration and as the interface between its four layers. Beyond storing case parameters, the hierarchical configuration represents executable modelling knowledge concerning geometries, bodies, materials, actions, particle resolution, and temporal and output controls. It separates information specific to each case from solver source code while making the model hierarchy and object relationships explicit.

\begin{figure}[H]
    \centering
    \includegraphics[
        width=0.98\textwidth,
        keepaspectratio
    ]{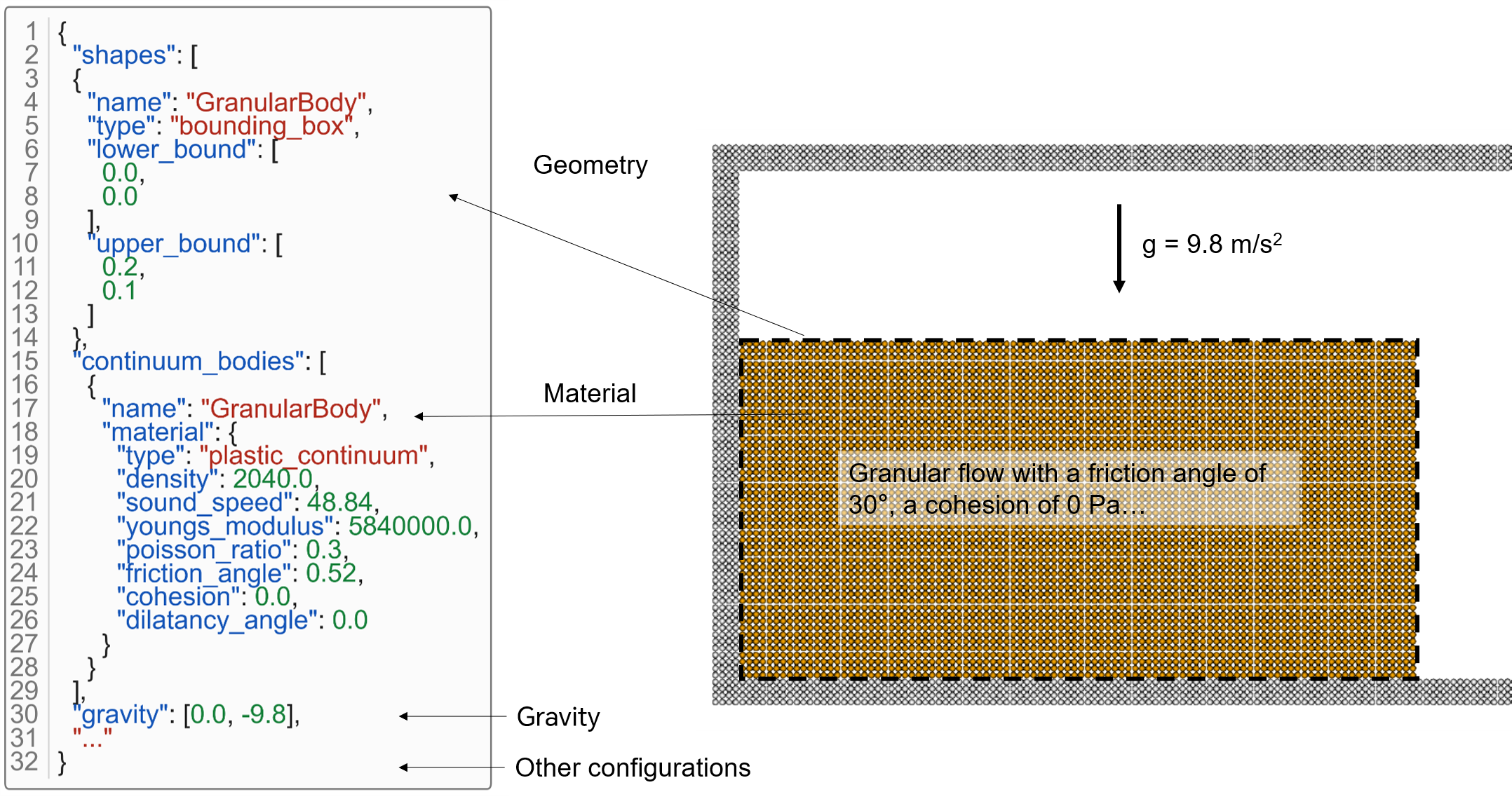}
    \caption{Mapping from a structured JSON configuration to the initial SPH particle model.}
    \label{fig:structured_configuration}
\end{figure}

Fig.~\ref{fig:structured_configuration} illustrates how this representation maps to an initial SPH particle model. The \texttt{shapes} entry defines a \texttt{GranularBody} as a bounding box through its lower and upper bounds; the particle generator fills this region to form the initial granular body shown in yellow. The object with the same name in \texttt{continuum\_bodies} assigns the constitutive model, density, elastic properties, friction angle, cohesion, and dilatancy angle to these particles. The global \texttt{gravity} vector sets the downward body force, while the surrounding wall geometry is discretised into the fixed boundary particles shown in grey. Other blocks, omitted from the excerpt, specify particle spacing, observation quantities, temporal controls, and output settings.

Unique names link geometry definitions with their bodies, materials, and boundary assignments, making the JSON configuration an executable representation of the SPH case rather than a flat parameter list. Deterministic builders parse this hierarchy to instantiate the supported geometries, particles, materials, interactions, and numerical procedures. The same representation can therefore be validated, previewed, revised, reused, and executed without editing solver source code, while the LLM configures supported components instead of generating arbitrary code \citep{permann2020moose,gaston2009moose,wilson2014best,liu2022geondt}.
\subsection{Engineering knowledge for initial SPH configuration generation}
\label{sec:initial_generation}

As illustrated in Fig.~\ref{fig:workflow}, the LLM receives a case-specific request in natural language together with three complementary forms of engineering knowledge:

\textit{(a) Request in natural language.} The researcher provides the physical intent and information that varies by case, including geometry, terrain data, material properties, particle spacing, boundary conditions, and required outputs. The request does not need to reproduce every field of an executable SPH configuration.

\textit{(b) Executable prior modelling knowledge.} The framework automatically selects a supported example configuration according to the problem type. This representation encodes the available geometries, bodies, materials, boundary settings, solver controls, their relationships, and a compatible constitutive choice. It anchors generation to an executable model hierarchy, retains stable settings, and allows the LLM to update only the fields required by the case \citep{brown2020language}.

\textit{(c) Structural and physical rules.} Schema constraints formalise structural and relational knowledge by defining required fields, data types, vector dimensions, supported alternatives, and units \citep{geng2025structured}. Physics-informed rules represent domain knowledge through admissible parameter ranges and relations among coupled quantities \citep{fan2026domain}; for example, angles use radians, the dilatancy angle remains below the friction angle, and the elastic constants satisfy the relations for isotropic elasticity.

The LLM integrates the case intent with these explicit knowledge representations to generate a candidate SPH configuration for validation. It can be deployed locally through Ollama or accessed through an online API, with both modes using the same represented knowledge and downstream workflow.

\subsection{Validation and correction against represented knowledge}
\label{sec:validation_repair}

\begin{figure}[H]
    \centering
    \includegraphics[
        width=0.8\textwidth,
        keepaspectratio
    ]{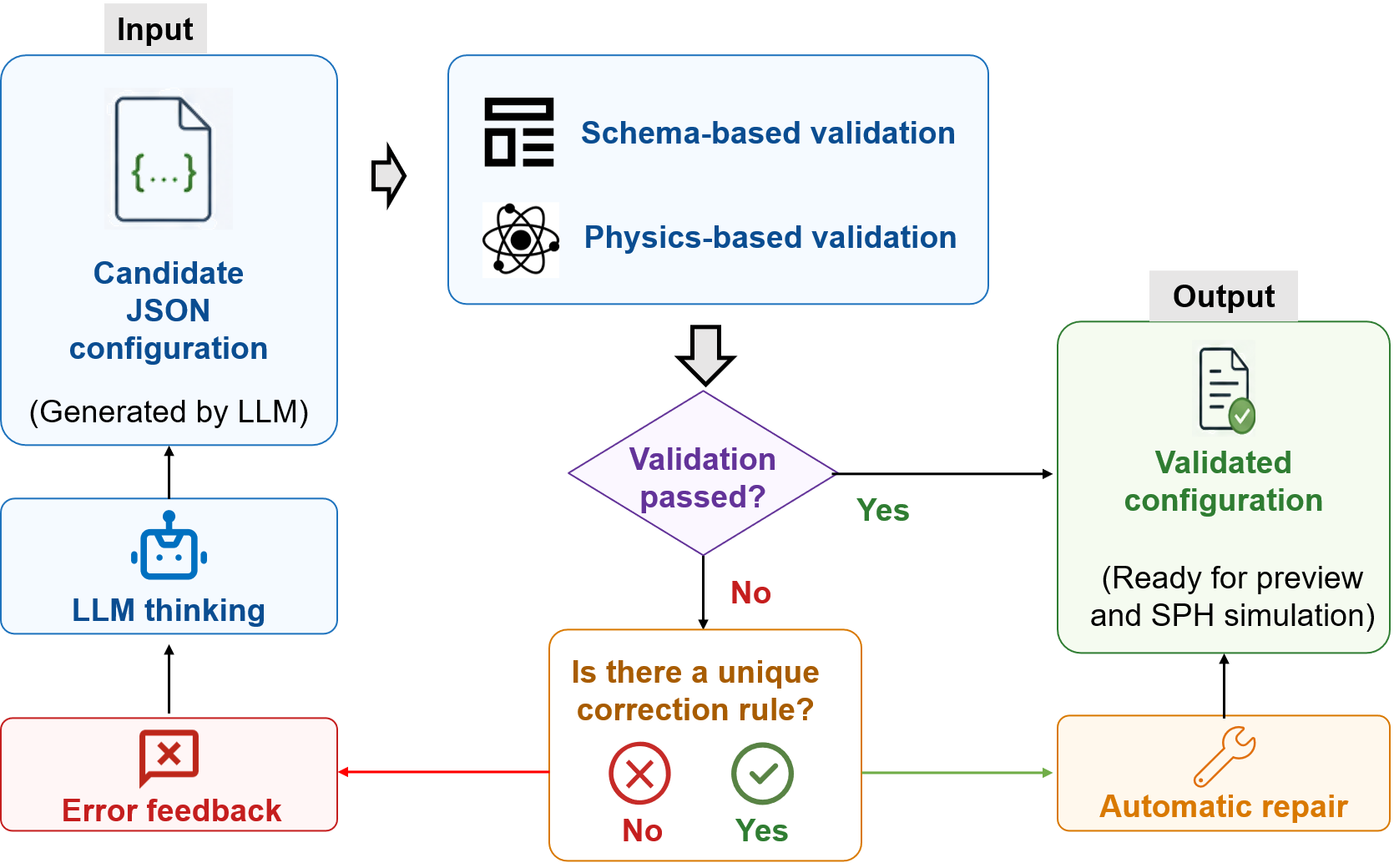}
    \caption{Validation and correction through deterministic repair and LLM revision.}
    \label{fig:validation}
\end{figure}

Each candidate SPH configuration is checked against the same structural and physical knowledge that guides its generation (Fig.~\ref{fig:validation}). This compliance check verifies that the LLM has interpreted the request correctly and assembled the supported components into a structurally and physically valid configuration, rather than introducing a separate set of rules \citep{geng2025structured}.

If the LLM misunderstands the request or produces an error caused by hallucination, the validator identifies the affected location and violated knowledge constraint. Errors with a unique solution are repaired deterministically; otherwise, the localised feedback and current configuration are returned to the LLM, which revises only the affected entries. The revised configuration is checked again before it can proceed to preview or simulation \citep{madaan2023self}. This process turns represented engineering knowledge into enforceable safeguards rather than relying on the LLM to judge its own output.
\subsection{Visual preview and updates in natural language}
\label{sec:preview_execution}

\begin{figure}[htbp]
    \centering
    \includegraphics[
        width=0.8\textwidth,
        keepaspectratio
    ]{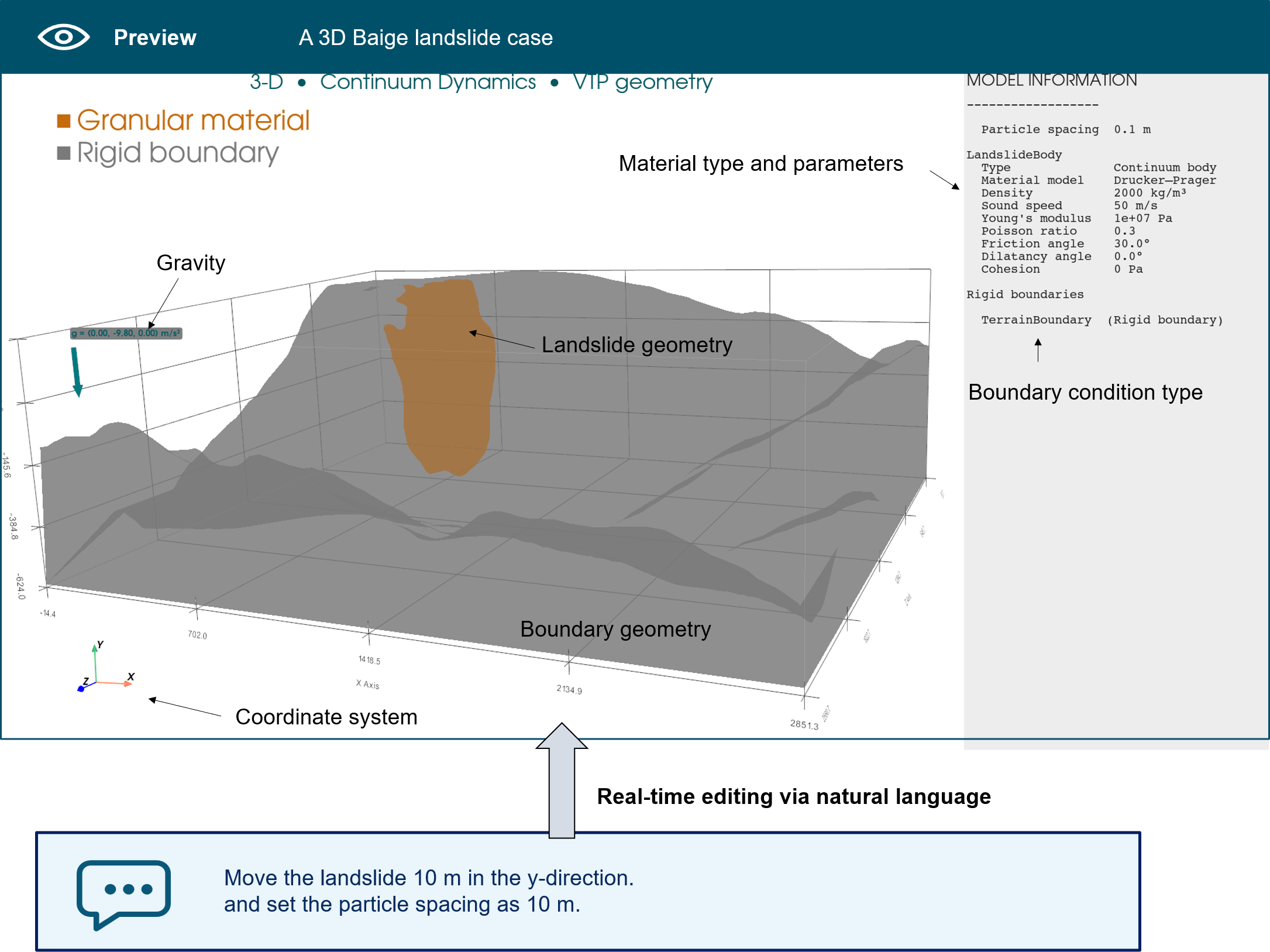}
    \caption{3D preview of a generated SPH configuration.}
    \label{fig:configuration_preview}
\end{figure}

The preview and simulation layer begins with human inspection of the validated configuration. Fig.~\ref{fig:configuration_preview} presents a representative
3D preview generated from a validated SPH configuration. The
preview is implemented using PyVista, a Python interface to the Visualization
Toolkit (VTK) \citep{sullivan2019pyvista}. Geometry, particle, body, and
material information stored in the SPH configuration is converted into
3D visual objects. This allows the researcher to inspect the
computational domain, terrain, initial landslide body, particle distribution,
boundary conditions, gravity direction, and material assignments. Key settings,
such as the selected material model and particle spacing, can also be displayed
alongside the model. The preview therefore makes it easier to identify spatial
or modelling errors that may not be evident from the configuration alone, such as
an incorrectly positioned landslide body, an unsuitable geometry size, or an
unintended boundary assignment.

After inspecting the preview, the researcher can describe any required change
in natural language. Typical updates include modifying the geometry, material
properties, particle spacing, boundary conditions, or output settings. The LLM
interprets the new instruction together with the current configuration and
updates the relevant entries, rather than generating a new case from the
beginning. The revised configuration is then returned to the same validation
and preview procedure before simulation. This process enables intuitive and
iterative model refinement without requiring the researcher to edit the
configuration manually.

Once the configuration has been validated, deterministic builders instantiate the geometries, particles, bodies, materials, interactions, and numerical procedures required by the selected example configuration, thereby constructing the executable SPH model passed to the solver.

After the SPH simulation is completed, the
researcher can inspect the results and provide further instructions in natural language
when additional changes are required. The updated configuration
is then revalidated, previewed, and executed again, forming an iterative loop
between model construction, numerical simulation, and revision guided by the researcher.

\subsection{SPH model}
\label{sec:sph_formulation}

The deterministic simulations in this study use an SPH formulation based on a Riemann solver, which evaluates interparticle interactions to provide stable pressure and momentum transfer \citep{zhang2017weakly, li2026unified}. Granular deformation is represented by the Drucker--Prager elastoplastic model \citep{bui2008lagrangian}. Selection of the granular flow example configuration automatically supplies this constitutive model and its compatible solver settings, while the generated SPH configuration provides the geometry, material parameters, resolution, and controls for each case. Full details of the SPH formulation and constitutive treatment are given by \citet{li2024Dambreach} and \citet{zhang2024riemann}.

\section{Applications to 2D and 3D granular flows}
\label{sec:applications}

The workflow is demonstrated through a 2D granular column collapse \citep{nguyen2017new} and the 3D Baige landslide. The cases examine whether the same represented knowledge and configuration interface can support model construction across different dimensionalities, geometry descriptions, and levels of configuration complexity. Configurations were generated with the OpenAI gpt-oss-20b reasoning model, whose weights are openly available \citep{openai2025gptoss}, through an endpoint hosted on NVIDIA Build (\url{https://build.nvidia.com/}). The LLM, endpoint, represented knowledge, and validation procedure were kept unchanged across the two applications and subsequent controlled comparisons. The endpoint provides online inference with consistent performance across different hardware platforms.

\subsection{2D granular column collapse}
\label{sec:column_collapse_case}

The 2D case consists of a rectangular granular column released onto a horizontal rigid base \citep{bui2008lagrangian,nguyen2017new}. Under gravity, the initially rectangular granular material undergoes large deformation, moves along the base, and finally forms a deposit.

\begin{figure}[H]
    \centering
    \includegraphics[width=0.8\textwidth]{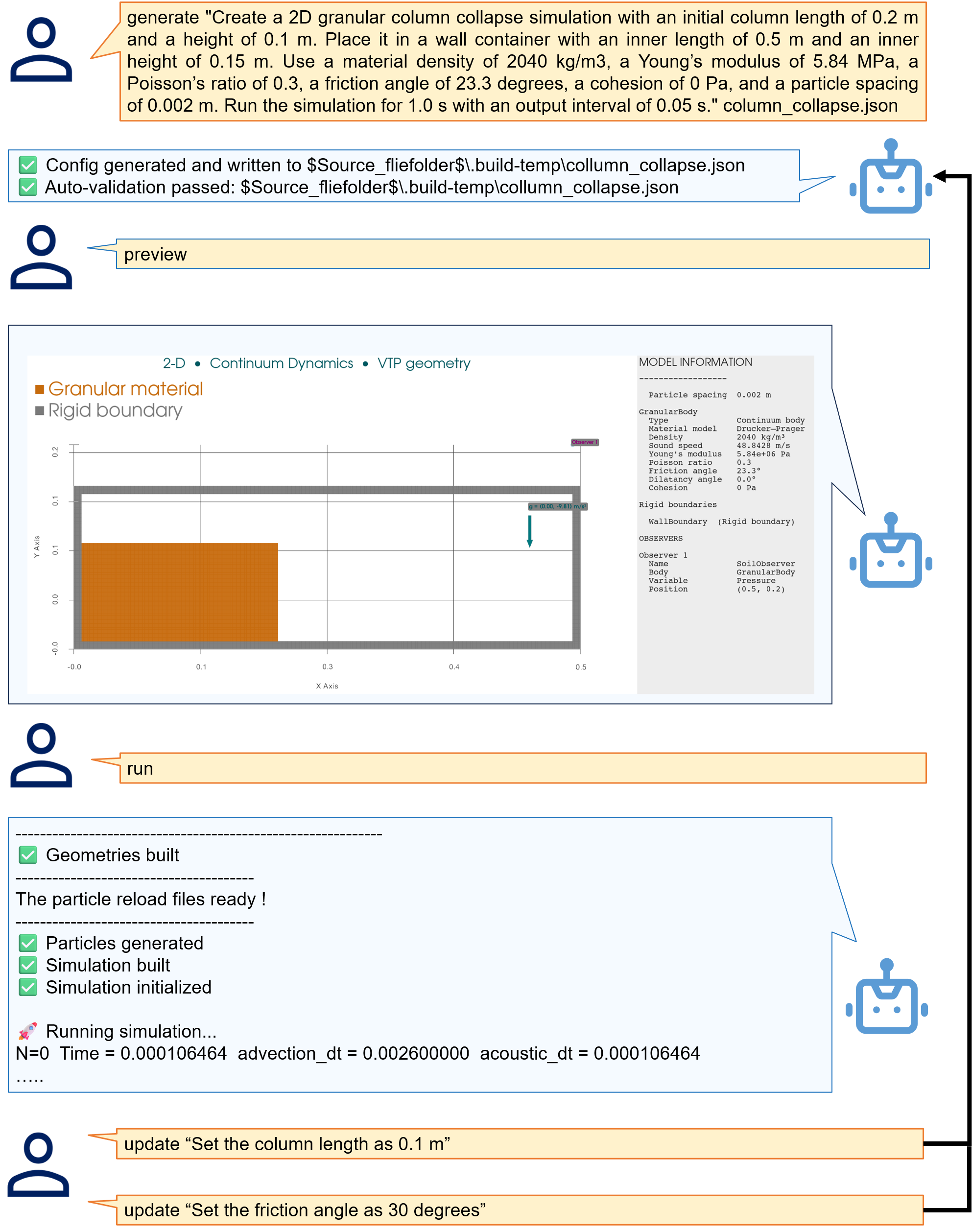}
    \caption{LLM generation, preview, execution, and updating of the
    granular column model.}
    \label{fig:column_chat_procedure}
\end{figure}

Fig.~\ref{fig:column_chat_procedure} shows the complete interaction sequence from the initial request to model generation, inspection, execution, and updating. The researcher first requests a 2D granular column with an initial length of 0.2~m and height of 0.1~m inside a 0.5~m long and 0.15~m high rigid container. The same instruction supplies the density, Young's modulus, Poisson's ratio, friction angle, cohesion, particle spacing, simulation duration, and output interval. The framework then selects the 2D granular flow example configuration, generates and writes the SPH configuration, and reports that automatic validation has passed. In response to the preview command, it displays the orange granular particles within the grey rigid boundary, together with the direction of gravity and a summary of the material type, particle spacing, derived sound speed, and pressure observer. This visualisation allows the researcher to check the geometry, boundary assignment, material parameters, and observer location before execution. 

When the run command is issued, the deterministic workflow builds the geometries, generates the particles, constructs and initialises the executable SPH model, and begins time integration while reporting the simulation time and numerical time step sizes. The researcher can then issue targeted update commands, illustrated by reducing the column length to 0.1~m and increasing the friction angle to $30^\circ$. Each update changes only the requested entry and returns the revised configuration to the same validation, preview, and execution workflow.

\begin{figure}[H]
    \centering
    \includegraphics[width=0.8\textwidth]{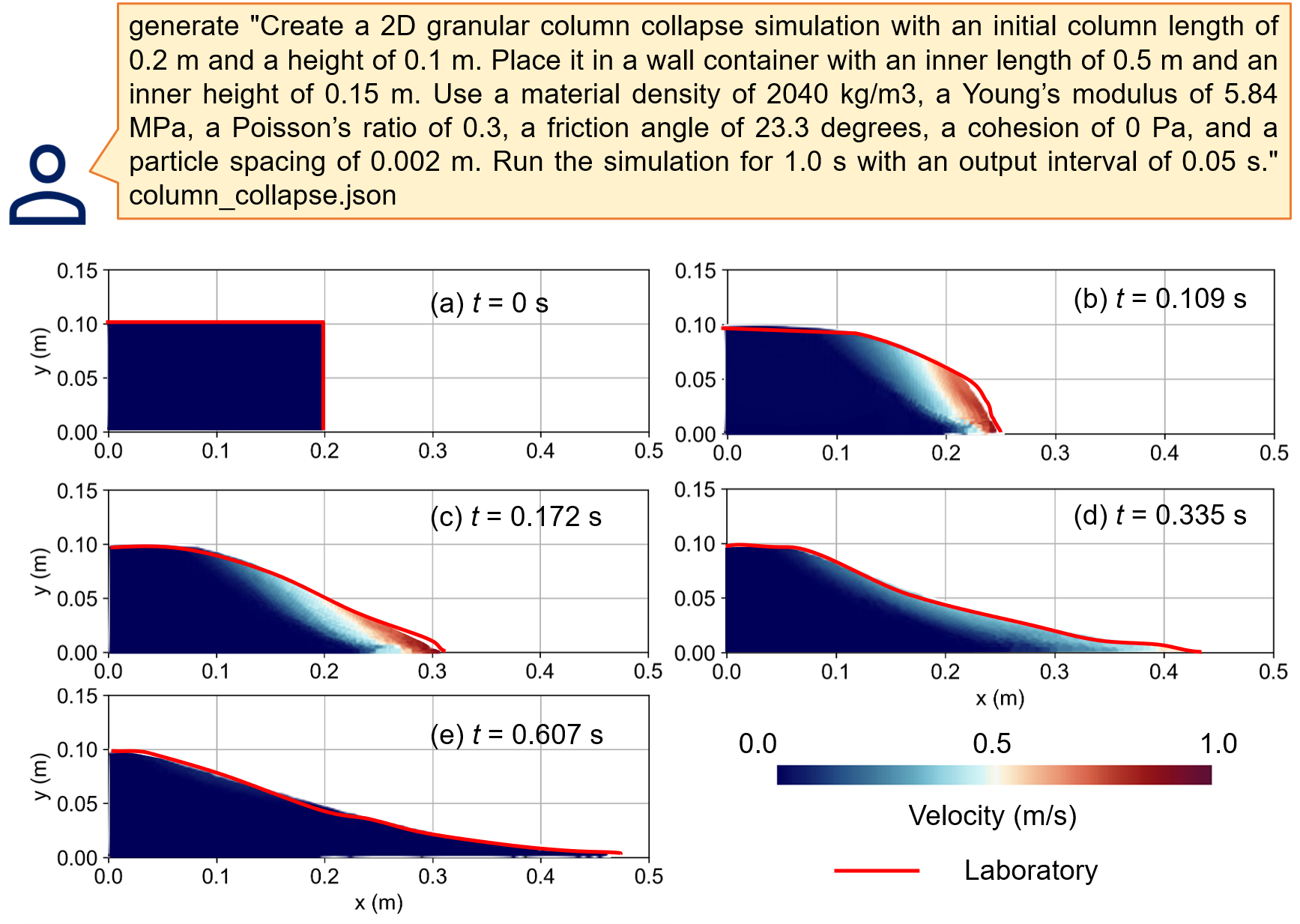}
    \caption{SPH simulation results obtained using the LLM-generated configuration, with experimental contours from \citet{nguyen2017new} for comparison.}
    \label{fig:column_baseline_results}
\end{figure}

Fig.~\ref{fig:column_baseline_results} compares the simulated velocity field and free surface with the experimental contours of \citet{nguyen2017new} at successive stages of the collapse. The initially rectangular column is first at rest. After release, its unsupported right face deforms and accelerates outwards, producing a curved free surface and an advancing basal front. The mobilised region subsequently propagates upwards and inwards through the column while the material spreads along the base. In the final stage, the motion decelerates and the column transforms into a thin deposit. The simulated surface remains close to the experimental contour throughout this transition from initial failure to spreading and deposition.

\begin{figure}[htbp]
    \centering
    \includegraphics[width=0.8\textwidth]{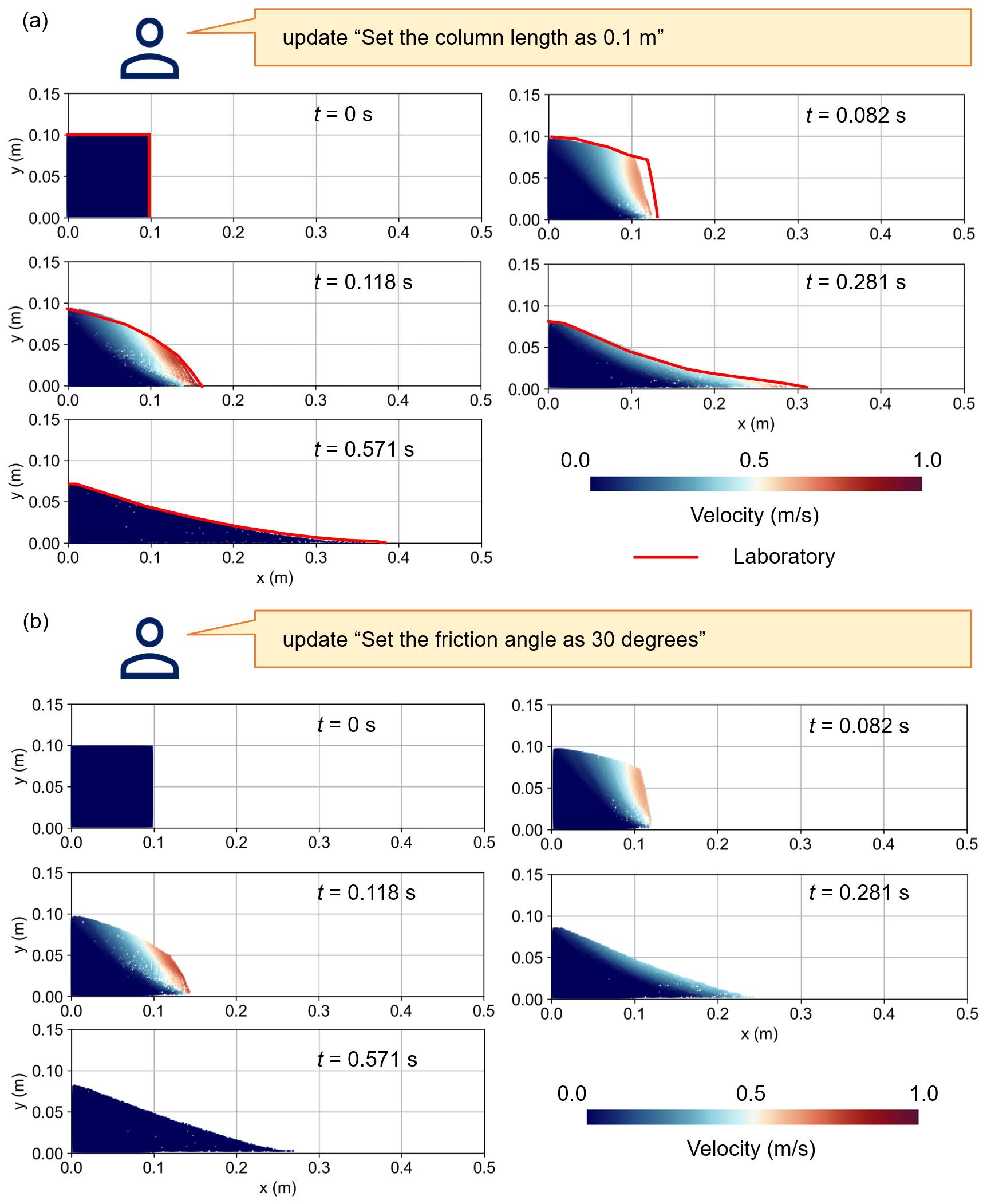}
    \caption{SPH results after updates in natural language:
    (a) update to column length and comparison with the experimental results of
    \citet{nguyen2017new}; and (b) update to internal friction angle.}
    \label{fig:column_two_updates}
\end{figure}

Two updates in natural language were then applied (Fig.~\ref{fig:column_two_updates}). In the upper sequence, reducing the column length from 0.2 to 0.1~m shortens the initial particle domain and reduces the mobilised volume. The motion remains a collapse driven by gravity followed by basal spreading, but the smaller mass limits the advance of the front and produces a shorter final runout. The evolving free surface remains close to the corresponding experimental contours during this change in geometry.

In the lower sequence, the shortened geometry is retained while the internal friction angle is increased to $30^\circ$. The stronger frictional resistance changes the motion from sustained outward spreading to more localised deformation and earlier arrest: the moving region narrows, the front advances less, and the final deposit becomes more compact. The two sequences distinguish the effects of geometry and material behaviour: column length primarily controls the mobilised volume and runout, whereas friction controls the extent and persistence of motion. They also show that the framework can update either type of parameter selectively while preserving the remainder of the validated configuration.

\FloatBarrier
\subsection{3D Baige landslide}
\label{sec:baige_landslide_case}

\begin{figure}[H]
    \centering
    \includegraphics[width=0.65\textwidth]{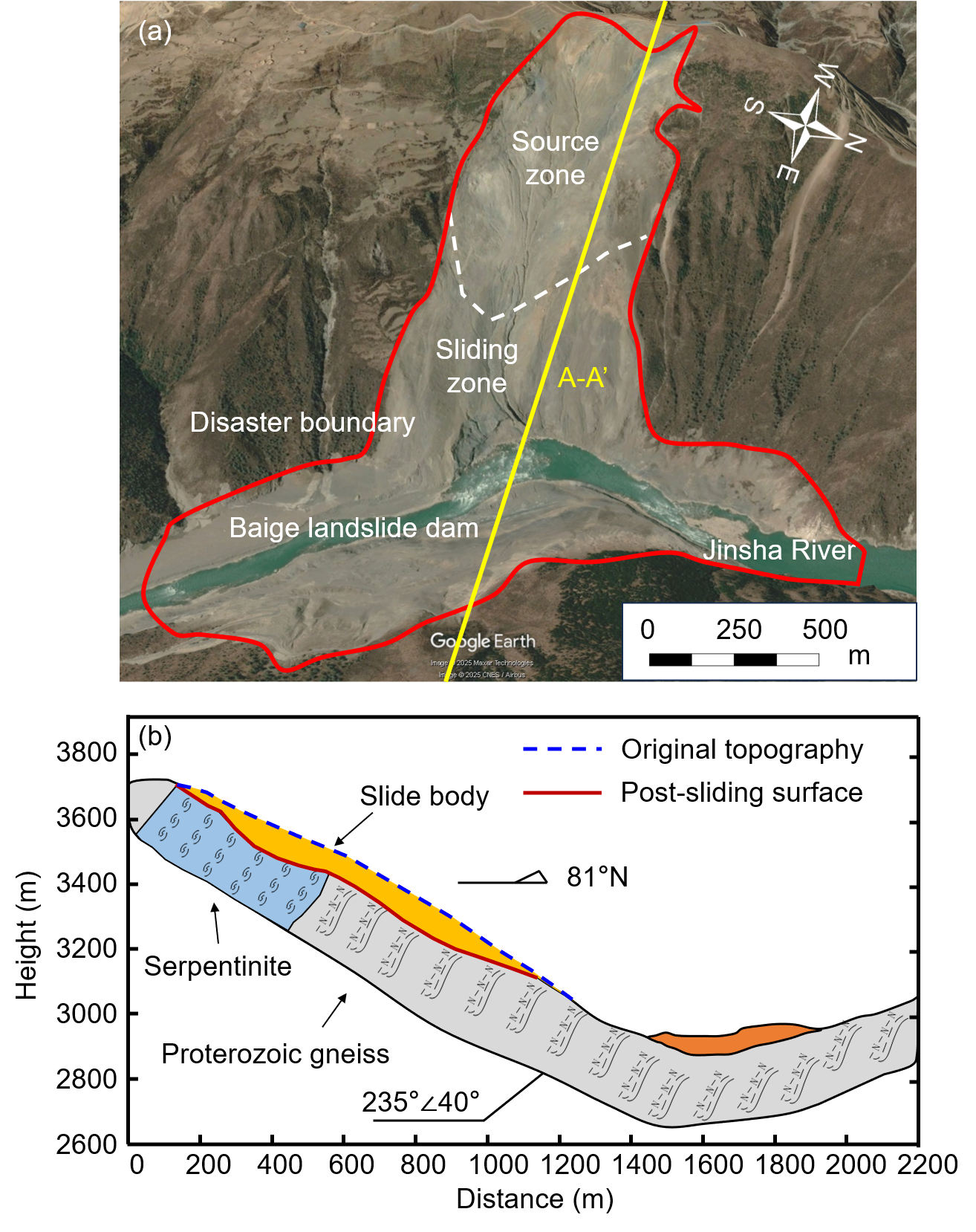}
    \caption{Overview of the 2018 Baige landslide:
    (a) remote sensing image hosted by Google Earth (\url{https://earth.google.com/}) and (b) longitudinal profile along
    A--A$'$ section (modified from \citet{xu2018baige}).}
    \label{fig:baige_site}
\end{figure}

The Baige landslide provides a complex 3D field application. On 10 October 2018, approximately $2.3\times10^{7}$~m$^{3}$ of material moved from the steep right bank of the upper Jinsha River and formed a landslide dam \citep{xu2018baige,zhang2020dynamics}. In Fig.~\ref{fig:baige_site}(a), the remote sensing image identifies the source zone, sliding zone, overall disaster boundary, landslide dam, and Jinsha River, together with the A--A$'$ section line. The reconstructed longitudinal profile in Fig.~\ref{fig:baige_site}(b) shows the slide mass extending from the steep source slope to the deposit at the valley floor and provides the geometric basis for the 3D model.

\begin{figure}[H]
    \centering
    \includegraphics[width=0.65\textwidth]{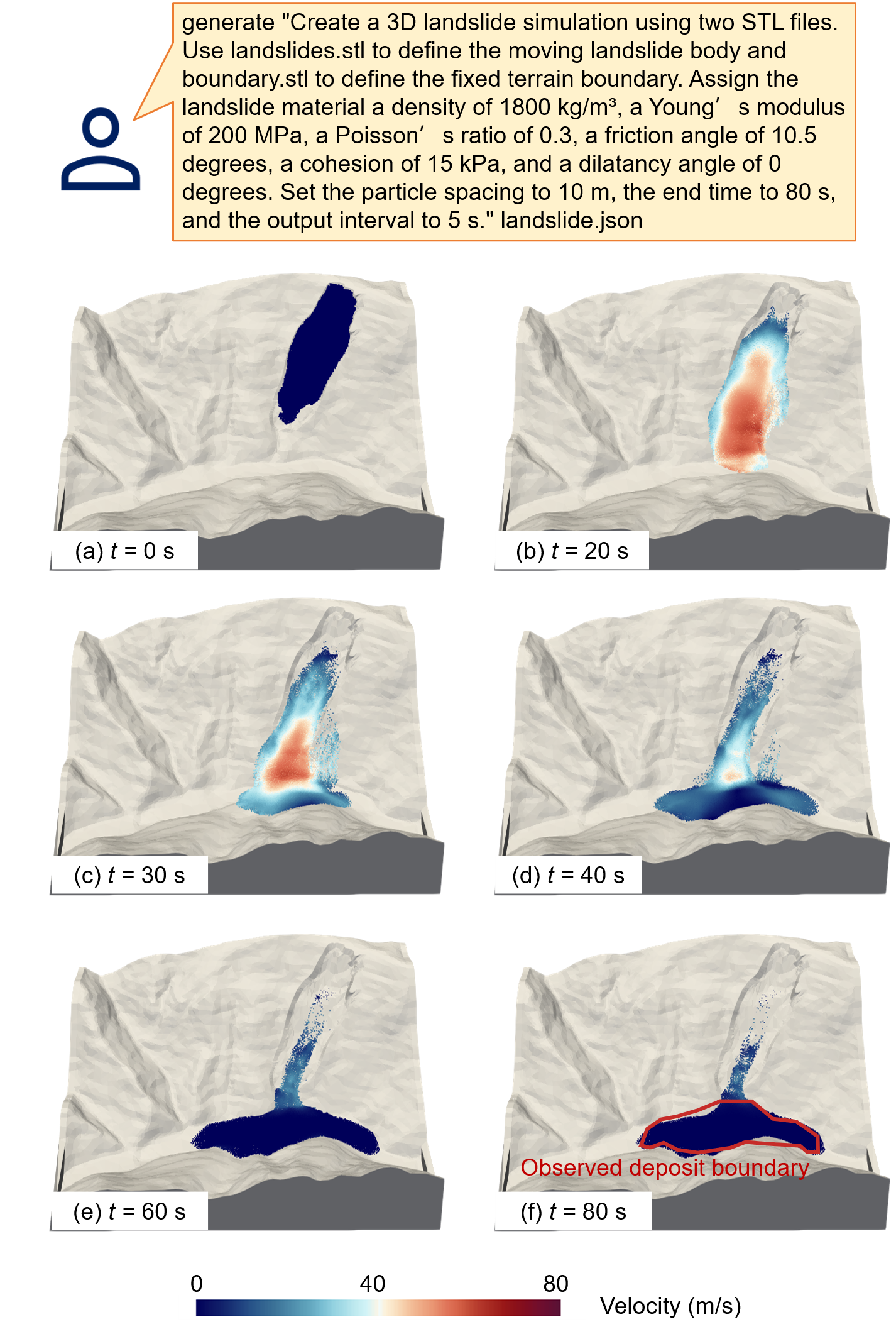}
    \caption{Simulation of the 2018 Baige landslide generated with the proposed framework at $t=0$, 20, 30, 40, 60, and 80~s. The observed deposit boundary \citep{li2023river} is shown as a red outline.
}
    \label{fig:baige_simulation}
\end{figure}

The initial slide body and surrounding terrain were supplied as 3D shape data in STL format. The instruction assigned their moving and fixed roles and specified the density, elastic properties, friction angle, cohesion, particle spacing, duration, and output interval. The framework then generated the SPH configuration, imported the two shapes, and placed the initial landslide body on the terrain, as shown at $t=0$ in Fig.~\ref{fig:baige_simulation}.

The subsequent panels in Fig.~\ref{fig:baige_simulation} show the evolution from rapid downslope motion to lateral spreading and deposition. The slide body first elongates along the valley, with the fastest material concentrated in the central and lower regions. As the front reaches the valley floor, the motion changes from predominantly downslope translation to pronounced lateral spreading through the river corridor. The velocity then decreases as the moving mass dissipates energy and forms a broad deposit across the valley. In the final state, most of the material has stabilised, allowing the simulated deposit to be compared directly with the observed boundary shown in red.

The final deposit extends approximately 600~m downslope and 1500~m laterally, with a shape and extent consistent with the observed boundary \citep{li2023river}. The case demonstrates that instructions in natural language and shape data at field scale can be converted into an executable 3D SPH model over complex terrain.
\section{Engineering knowledge for hallucination mitigation and configuration stability}\label{sec:discussion}

\subsection{Comparison design, metrics, and overall generation stability}\label{sec:discussion_component_design}

To evaluate the stability of the complete workflow and quantify how each engineering knowledge representation mitigates hallucination errors, the full framework was compared with three profiles that removed one component at a time: \textit{No schema}, \textit{No physics}, and \textit{No example configuration}. These profiles remove structural knowledge, physical knowledge, and executable prior modelling knowledge, respectively. Each profile was run ten times for both the 2D column collapse and 3D landslide introduced in Section~\ref{sec:applications}, using the same request and LLM settings. This procedure produced 80 final configurations. For comparison, each configuration was treated as a list of field paths and their values: $R$ and $G$ denote the paths in the reference and generated configurations, $M=R\cap G$ denotes the paths present in both, and $C\subseteq M$ contains those whose values also agree. A path found in only one configuration was counted as missing or extra, while a different value at a matched path was counted as incorrect; moving an item to the wrong part of the hierarchy therefore remained an error. These missing, extra, and incorrect entries were treated as observable manifestations of hallucination errors in the configurations. Numerical values were considered equal within relative and absolute tolerances of $10^{-6}$ and $10^{-9}$, respectively, while other values required exact agreement.

Three summary scores were used. Pipeline success rate (PSR) records whether the workflow completes and returns an executable configuration. Structural F1 (SF1) measures how closely the generated fields and their locations match the reference configuration. Content F1 (CF1) applies the same comparison but also requires the field values to be correct. The precision and recall values used to calculate SF1 and CF1 show whether a lower score is caused mainly by extra fields, missing fields, or incorrect values. The corresponding error counts provide a direct explanation of these differences.

PSR is the fraction of requested runs that produce an executable final configuration:
\begin{equation}
    \mathrm{PSR}=\frac{N_{\mathrm{ok}}}{N},
\end{equation}
where $N$ is the number of requested runs and $N_{\mathrm{ok}}$ is the number that completed successfully. PSR describes operational completion only; it does not measure similarity to the reference or imply that a deliberately removed check would have been passed.

SF1 combines structural precision $P_s$, the fraction of generated paths supported by the reference, and structural recall $R_s$, the fraction of required paths recovered:
\begin{align}
    P_s &= \frac{|M|}{|G|}, &
    R_s &= \frac{|M|}{|R|}, \\
    \mathrm{SF1} &= \frac{2 P_s R_s}{P_s + R_s}
    =\frac{2|M|}{|R|+|G|}.
\end{align}
SF1 therefore decreases when required paths are missing or unsupported paths are added, but it does not yet inspect the values stored at matched paths.

CF1 uses the same structure but counts a matched path only when its value is also correct. It is calculated from content precision $P_c$ and content recall $R_c$:
\begin{align}
    P_c &= \frac{|C|}{|G|}, &
    R_c &= \frac{|C|}{|R|}, \\
    \mathrm{CF1} &= \frac{2 P_c R_c}{P_c + R_c}
    =\frac{2|C|}{|R|+|G|}.
\end{align}
CF1 penalises both structural errors and incorrect values. A large difference between SF1 and CF1 means that many fields are in the correct locations but contain wrong values; similarly low scores indicate that missing or extra fields dominate. The corresponding error counts are $|R\setminus G|$ for missing entries, $|G\setminus R|$ for extra entries, and $|M\setminus C|$ for incorrect values.

All final SPH configurations could be parsed, so parse rate did not distinguish the profiles and was not retained as a principal metric. The landslide reference was obtained from the supported case configuration. The column collapse reference was the unanimous configuration produced by the ten runs of the complete workflow; its scores therefore quantify conformity to a stable canonical interface rather than agreement with an independently established physical ground truth.

Table~\ref{tab:component_overall} reports the three principal metrics and the mean numbers of missing, extra, and incorrect entries for each profile.
Across the ten repeated runs for each case, the complete framework achieved 100\% PSR, SF1, and CF1. Every final configuration was executable and conformed to its reference without missing, extra, or incorrect entries. Variation in the raw LLM output therefore did not propagate into the validated configurations under the tested conditions. The combined knowledge representations and deterministic checks prevented the observed hallucination errors from entering the final configurations.

The component removal profiles explain the knowledge basis of this stability. Removing structural or physical knowledge retained 100\% PSR, but their effects depended strongly on case complexity. Neither removal changed structural conformity in 2D, and only physics removal introduced one incorrect value. In 3D, removing schema reduced SF1 and CF1 to 84.80\% and 84.14\%, while removing physics reduced them further to 64.52\% and 45.16\%. Removing executable prior modelling knowledge had the largest operational effect: PSR fell to zero in both cases, accompanied by numerous missing and extra entries. Schema removal mainly added redundant structure, physics removal produced both structural and value errors in 3D, and removal of the example configuration disrupted the overall executable representation. Sections~\ref{sec:discussion_constraints} and~\ref{sec:discussion_template} examine these differences, and Section~\ref{sec:discussion_cross_case} synthesises their metric patterns.
\begin{table}[H]
    \centering
    \caption{Configuration quality under controlled component removal.}
    \label{tab:component_overall}
    \small
    \setlength{\tabcolsep}{4.5pt}
    \resizebox{\textwidth}{!}{%
    \begin{tabular}{llrrrrrr}
        \toprule
        Case & Profile & PSR (\%) & SF1 (\%) & CF1 (\%) & Missing & Extra & Incorrect \\
        \midrule
        \multirow{4}{*}{2D column collapse}
          & Full framework & 100 & 100.00 & 100.00 & 0.0 & 0.0 & 0.0 \\
          & No schema      & 100 & 100.00 & 100.00 & 0.0 & 0.0 & 0.0 \\
          & No physics     & 100 & 100.00 &  97.92 & 0.0 & 0.0 & 1.0 \\
          & No example configuration &   0 &  23.58 &  21.95 & 37.0 & 29.6 & 0.7 \\
        \midrule
        \multirow{4}{*}{3D landslide}
          & Full framework & 100 & 100.00 & 100.00 & 0.0 & 0.0 & 0.0 \\
          & No schema      & 100 &  84.80 &  84.14 & 0.3 & 12.4 & 0.3 \\
          & No physics     & 100 &  64.52 &  45.16 & 5.0 & 28.0 & 9.0 \\
          & No example configuration &   0 &  41.68 &  36.82 & 16.3 & 36.5 & 2.2 \\
        \bottomrule
    \end{tabular}%
    }
\end{table}
\FloatBarrier

\subsection{Effects of structural and physical knowledge}\label{sec:discussion_constraints}

The unchanged 2D No schema profile contrasts with the lower structural and content agreement recorded in 3D (Table~\ref{tab:component_overall}). Inspection of the 3D configurations showed that missing and incorrect entries remained rare, whereas each run added redundant geometry, most often a \texttt{WallOuterBox} and an additional compound \texttt{WallBoundary} alongside the imported terrain.

Removing physical guidance produced a pattern dominated by value errors. In 2D, the only mismatch was the sound speed of 50.0 from the example configuration rather than the derived value of 48.84, so structural agreement was unchanged and only CF1 decreased. In 3D, the retained value of 50.0 differed substantially from the derived value of 304.29. The stored 3D profile also includes the effects of schema repair and fallback to the example configuration identified by the audit of individual stages.

The results reveal two distinct forms of hallucination error and the corresponding functions of the represented knowledge. Removing schema knowledge primarily introduced extra or redundant structures, showing that formal field and relationship constraints preserve a coherent hierarchy as configuration complexity increases. Removing physical knowledge primarily affected parameter values and derived quantities, as indicated by the larger reduction in CF1 than in SF1. Sound speed is the only visible physics difference in the present cases, but the represented physical knowledge is not limited to this quantity. For example, if the 3D request specifies an inconsistent sound speed of 100, the complete workflow recalculates it from the validated material properties and replaces it with 304.29 before execution. Other supported inputs are corrected in the same way when they violate predefined physical ranges or deterministic relations.

\begin{figure}[H]
    \centering
    \includegraphics[width=1.0\textwidth,height=0.88\textheight,keepaspectratio]{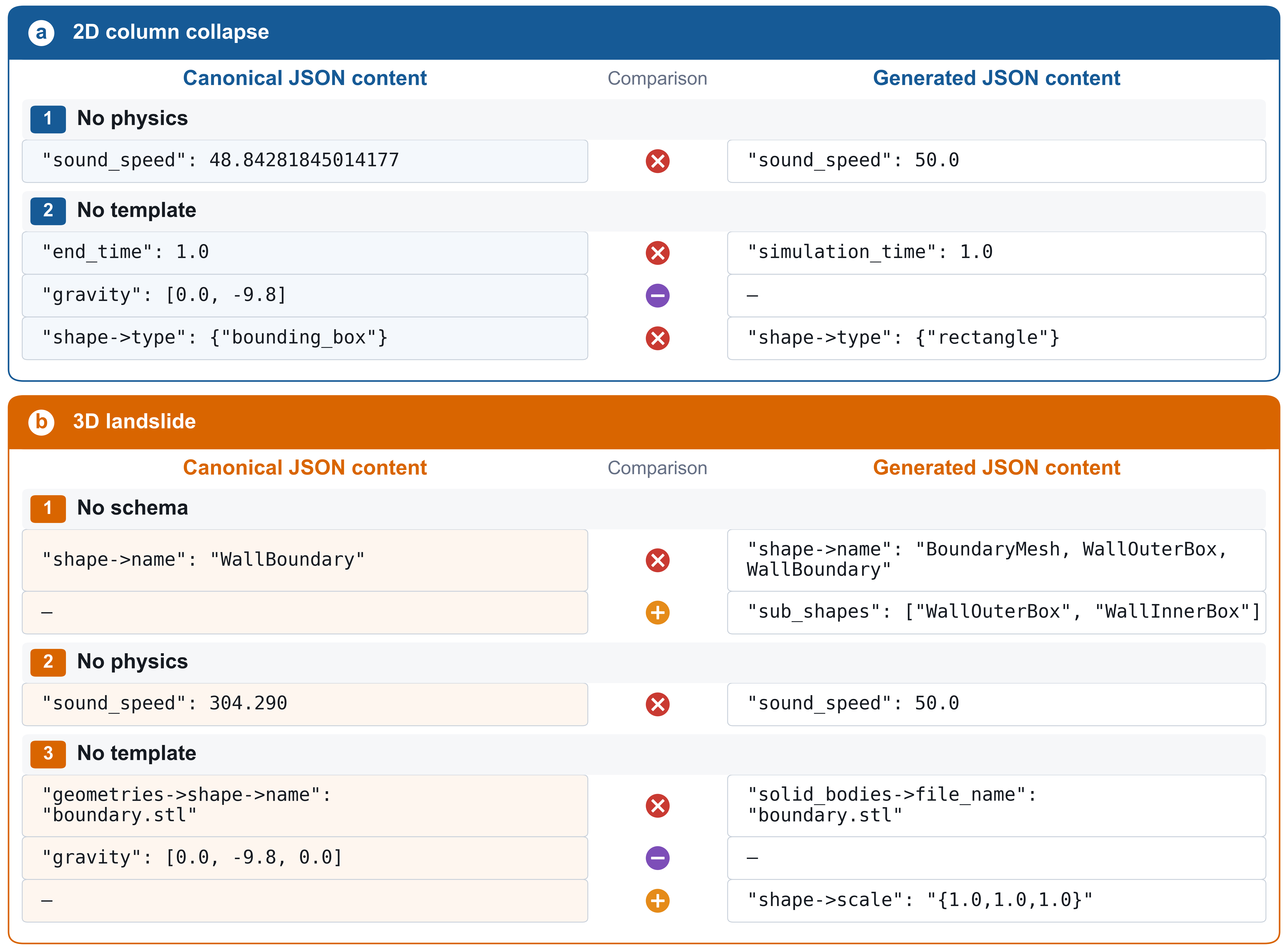}
    \caption{Representative configuration differences caused by removing schema, physical guidance, or the example configuration.}
    \label{fig:discussion_json_examples}
\end{figure}

\subsection{Effect of executable prior modelling knowledge}\label{sec:discussion_template}

The zero pipeline success and low configuration agreement of the No example configuration profiles (Table~\ref{tab:component_overall}) corresponded to a consistent failure pattern. In 2D, \texttt{end\_time} was renamed, gravity was omitted, and the supported bounding box type was replaced by a rectangle. In 3D, the path to the geometry file was relocated under a non-canonical body, gravity was again omitted, and an unsupported scale field was added (Fig.~\ref{fig:discussion_json_examples}). The nonzero SF1 and CF1 scores show that recognisable physical content remained, but it was not organised into a reliably executable form.

The example configuration therefore does more than supply default values: it records executable prior modelling knowledge. It defines the hierarchy expected by the deterministic SPH builder and supplies the common structure on which the schema and physics rules operate. Without this anchor, locally plausible fields generated by the LLM do not form an executable program interface.

\FloatBarrier

\subsection{Synthesis of knowledge contributions across cases}\label{sec:discussion_cross_case}

\begin{figure}[H]
    \centering
    \includegraphics[width=\textwidth]{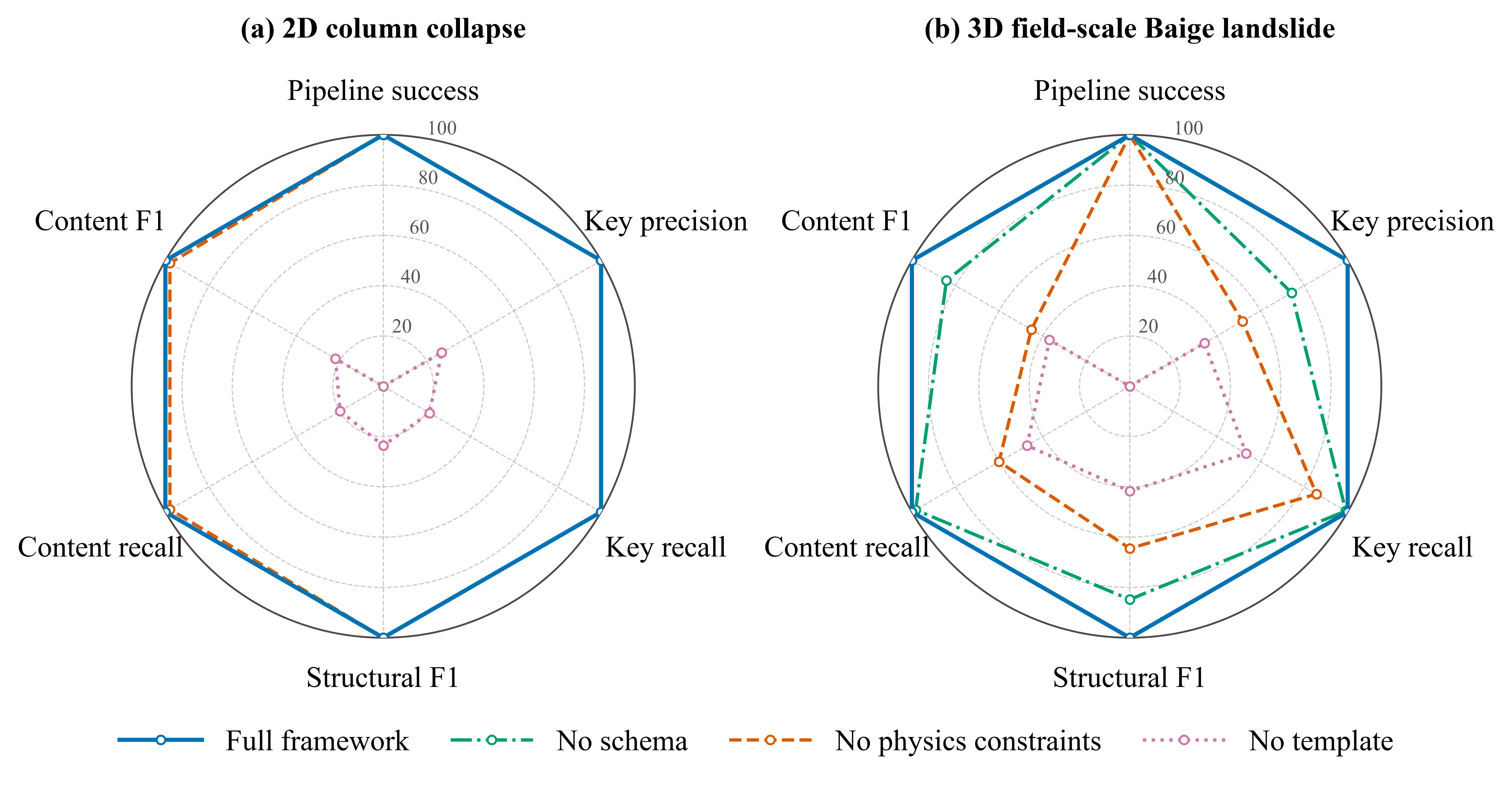}
    \caption{Configuration quality profiles for (a) the 2D column collapse and (b) the 3D Baige landslide at field scale.}
    \label{fig:discussion_component_radar}
\end{figure}

The radar plots in Fig.~\ref{fig:discussion_component_radar} present the three summary scores from Table~\ref{tab:component_overall} together with three supporting measures. All axes range from 0 to 100, and a higher value indicates a better result. Pipeline success is the percentage of runs that produce an executable configuration. A key is simply the location of a field in the JSON configuration: key precision shows how many generated field locations are supported by the reference, while key recall shows how many required field locations are recovered. Structural F1 balances these two measures. Content recall is stricter because a required field counts only when both its location and value are correct, and Content F1 summarises the overall agreement of field locations and values. The label \textit{No template} in the figure corresponds to \textit{No example configuration} in Table~\ref{tab:component_overall}, while \textit{No physics constraints} corresponds to \textit{No physics}. Each axis is considered separately; the polygon area is not used as a combined score.

For the 2D column collapse, the Full framework and No schema profiles overlap at 100\% on every axis. This shows that removing the schema had no measurable effect in this simple case. The No physics constraints profile also retains complete pipeline success and agreement in field locations, but its content scores decrease slightly because one derived value is incorrect. In contrast, the No template profile reaches zero pipeline success and has low scores on all other axes. Some requested fields are still present, but they are incomplete and cannot be assembled into an executable SPH configuration.

The differences are clearer for the 3D landslide. The No schema profile still completes every run and recovers almost all required fields, but its lower key precision shows that it adds fields that are not needed. Its structural and content F1 scores therefore decrease by similar amounts. Removing physics constraints causes a broader decline: fewer required fields are recovered, more unnecessary fields are added, and more retained fields contain incorrect values. This is why Content F1 falls much farther than Structural F1. The recorded No physics constraints result also includes schema repair and fallback to the example configuration, so it represents the final workflow output rather than the effect of physical guidance in isolation. The No template profile again has zero pipeline success. Its nonzero scores on the remaining axes show that it retains parts of the requested information, but not enough to produce an executable configuration.

The radar plots distinguish the roles of the three knowledge representations. Executable prior knowledge anchors generated information to a solver-compatible hierarchy. Structural knowledge matters more as the number of fields and object relationships grows, whereas physical knowledge protects case-dependent and derived values. Only the Full framework reaches 100\% on every axis in both cases, although removing the schema has no measurable effect in the simpler 2D case. These findings indicate mitigation, not elimination, of hallucination. Within the present applications, the represented knowledge and its enforcement keep the observed generation errors out of the final configuration; behaviour beyond the supported structures and rules remains untested.

\FloatBarrier

\subsection{Generation efficiency, application prospects, and current scope}\label{sec:discussion_prospects}
\begin{figure}[H]
    \centering
    \includegraphics[width=0.7\textwidth]{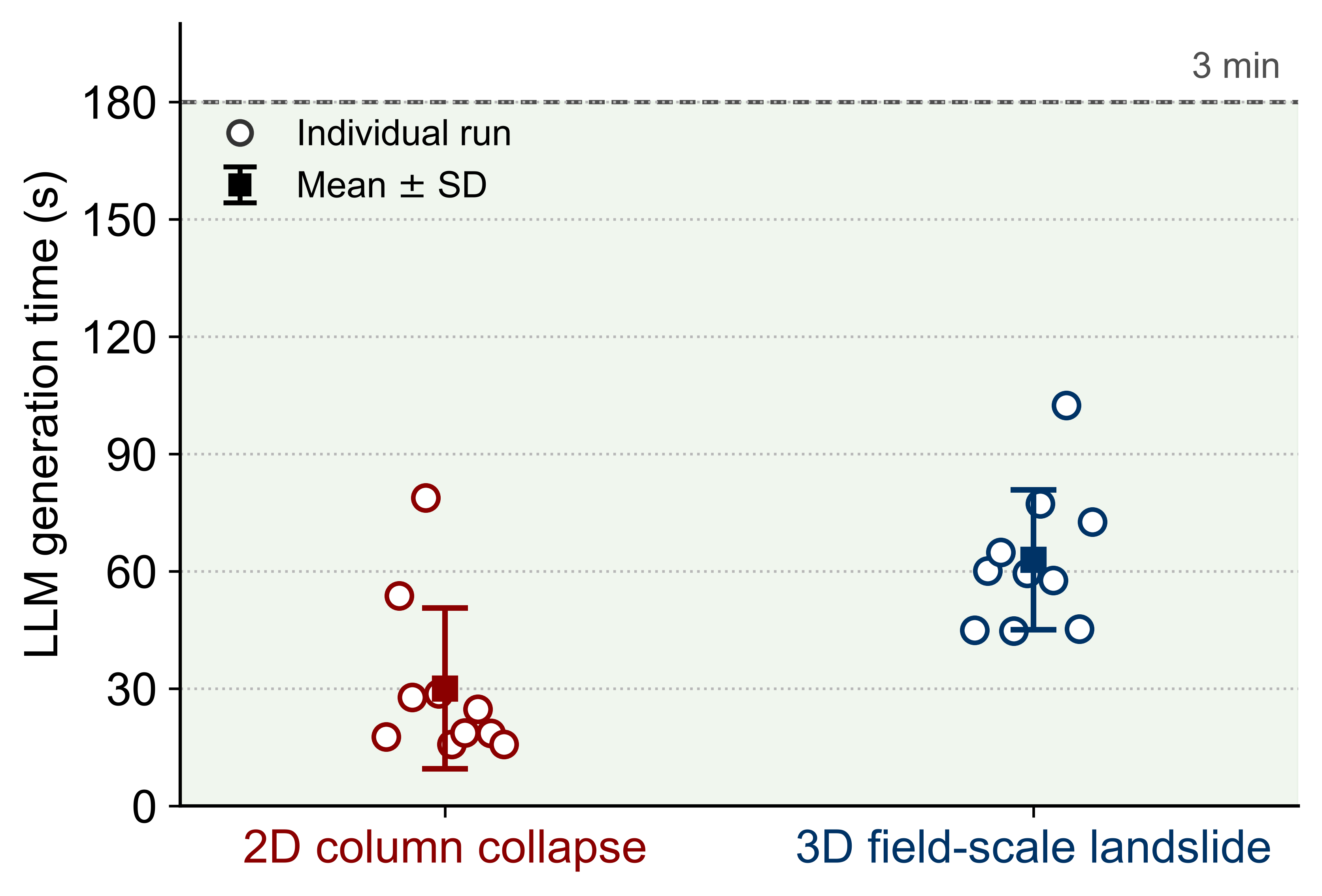}
    \caption{LLM generation times for the 2D and 3D cases, reported as mean $\pm$ standard deviation (SD).}
    \label{fig:generation_time}
\end{figure}

Ten outputs per case were used to evaluate generation efficiency (Fig.~\ref{fig:generation_time}). The mean generation times were $30.0\pm20.5$~s for the 2D column collapse and $62.9\pm17.9$~s for the 3D landslide, and all generation attempts completed in less than three minutes. Once the physical inputs and supported engineering knowledge are available, the framework can therefore convert a problem description in natural language into a validated configuration and an executable SPH landslide model within three minutes. This is particularly valuable to engineering geology researchers whose primary expertise lies in field investigation and laboratory characterisation rather than solver-specific configuration and numerical software development. The reported generation time covers configuration generation and validation, not field investigation, parameter calibration, human review, deterministic SPH execution, or analysis of simulation results.

Beyond efficiency, the framework supports researcher inspection and modification at both configuration and source code levels. The preview exposes the model setup, while instructions in natural language allow selected settings to be revised and revalidated against the same engineering knowledge. Because both the proposed framework and the underlying SPH execution code are open source, researchers familiar with the implementation can also modify or extend geometries, constitutive models, numerical formulations, physical constraints, and validation rules. This combination retains researcher control and provides a transparent, reproducible, and modifiable alternative to workflows limited to predefined software functions.

The present implementation uses natural language as its primary input and does not yet include processes such as transitions in flow regime within the landslide mass or coupled interaction between water and soil \citep{bui2021smoothed,li2024Dambreach}. Future development can incorporate more comprehensive physical formulations for pore pressure evolution, hydromechanical coupling, erosion, and entrainment. A multimodal LLM interface could further combine terrain models, remote sensing imagery, geological sections, monitoring records, and laboratory data when constructing an SPH case. Broader problem classes, parameter generation that represents uncertainty, and validation against independently curated field and laboratory observations are also required to establish predictive performance beyond configuration conformity.

\section{Conclusions}\label{sec:conclusion}

This study developed an open-source computational framework that provides a controlled interface between probabilistic LLM reasoning and deterministic numerical simulation. Example configurations encode executable prior modelling practice, schemas formalise structural constraints, and physics-informed guidance supplies physical rules. Automatic validation and repair then prevent remaining structural and physical inconsistencies caused by hallucination from reaching numerical execution. The framework was demonstrated through column collapse and the field-scale Baige landslide, with validated executable configurations generated within three minutes.

Repeated tests showed that the complete framework consistently produced validated and executable SPH models despite variability in raw LLM outputs. Component removal further revealed the complementary roles of the three safeguards: example configurations preserved the executable model hierarchy, schemas enforced structural conformity, and physical guidance maintained parameter consistency. Together, these safeguards substantially improved the reliability and reproducibility of LLM-based model construction.

Future work will extend the framework to more complex SPH applications, introduce multimodal inputs from terrain, imagery, monitoring, and experiments, and enable automated interpretation of simulation results for iterative model feedback and refinement.

\section*{CRediT authorship contribution statement}
Shuang Li: Conceptualization, Methodology, Writing: original draft. Ming Peng: Supervision, Writing: review and editing, Resources, Project administration, Funding acquisition. Zhenming Shi: Supervision, Resources, Writing: review and editing. Dong Wu: Methodology, Resources, Writing: review and editing. Xiangyu Hu: Conceptualization, Methodology, Supervision, Resources, Writing: review and editing.

\section*{Declaration of Competing Interest}
The authors declare that they have no known competing financial interests or personal relationships that could have appeared to influence the work reported in this paper.

\section*{Declaration of generative AI and AI-assisted technologies in the manuscript preparation process}

During the preparation of this work, the authors used ChatGPT for language editing and to generate a schematic human icon in Fig. 1. The authors reviewed and edited all generated content and take full responsibility for the published article.

\section*{Data availability}
Data will be made available on request. The code is available as open source at \url{https://github.com/Xiangyu-Hu/SPHinXsim}.

\section*{Acknowledgements}
This work was supported by the National Natural Science Foundation of China (No. U23A2044), the Key Research and Development Project of Guangxi Province, China (No. AB25069121), and the Fundamental Research Funds for the Central Universities (No. 22120260407). This work was also supported by China Scholarship Council (No. 202506260381).

\section*{References}
\vspace{-0.8cm}
\renewcommand{\refname}{}
\bibliographystyle{elsarticle-harv-nodoi}
\bibliography{mybibfile}

\end{document}